# Using AI to deal with the state: paperwork, corruption, and what people want kept human

Yingda Lu
Associate Professor
University of Illinois, Chicago

## Abstract

People bring AI assistants to help them deal with the state, and many hold views on what AI should change in government. We examine both in 187,098 public interviews that an AI interviewer held with users of Claude, an AI assistant, in late 2026 (Handa et al. 2026). We use the tags released with the interviews and three country measures in 81 countries: compliance burden (the time and procedures that official requirements take), online public services, and control of corruption. Six tests were specified before any model was run.

We observe several findings that go against or qualify two expectations from earlier research. On one view, red tape creates openings for bribery, so people who want less red tape should also want less corruption. We find that wishes for less red tape (friction wishes) and wishes for less corruption or less concentrated power (integrity wishes) rarely come together. Among interviews with a wish about government, an integrity wish is present in 13.0% of those with a friction wish and in 28.2% of those without, a larger gap than for an unrelated kind of wish. We also find that, among interviews with either kind of wish, the share with an integrity wish decreases by 5.8 percentage points when control of corruption increases by one standard deviation. In an exploratory analysis among interviews with a wish about government, the share with a wish for less corruption decreases by 4.7 points when control of corruption increases by one standard deviation, and the share with a friction wish shows no clear association with control of corruption. On another view, previous literature suggests that people seek help where the state asks more of them, so AI should be used most where official procedures are heaviest. We find that 8.1% of interviews report using AI for official paperwork, and that this share increases with compliance burden only where online public services are strong. “AI for government” is therefore not one demand, and the pattern of use fits an assistant that adds to online public services, not one that stands in for them.

## 1 Introduction

AI is entering the relationship between people and the state from both sides. Governments deploy AI in services and decisions (Zuiderwijk et al. 2021). People, for their part, bring general-purpose AI assistants to their own dealings with public authorities. With the development of AI in recent years, they also have opinions on what AI should change in government and what should stay in human hands.

That relationship is not the same everywhere. Public administrations differ in three ways that matter here. Compliance burden is the time and the number of procedures that official requirements take. Online services is how far public services can be used online. Control of corruption is how well corruption in public office is held in check. We refer to the three together as the quality of public administration, and we measure each with a published country indicator (Section 3.2).

This paper asks two questions. Do people in countries with a different quality of public administration use AI differently in their dealings with the state? And do they want AI to change different things in government?

Our first question is about use. Dealing with public authorities costs people time, knowledge and nerves (Moynihan et al. 2015), and people have long relied on intermediaries such as accountants, lawyers, agents and relatives (Fredriksson 2014; Sambasivan et al. 2010). General-purpose AI assistants are a new kind of intermediary, and they are sometimes wrong (Jo et al. 2025; Wang and Suresh 2026). If an AI assistant works like other intermediaries, people should turn to it most where the state asks the most of them. An assistant can help most, however, when the procedure itself can be completed online. The link between use and compliance burden should then be stronger where online public services are more developed.

Our second question is about what people want AI to change in government. We call such a statement a government wish, and we separate two kinds. A friction wish asks for less red tape: less paperwork, faster and cheaper service, modernized systems or clearer rules. An integrity wish asks for less corruption or less concentrated power. We further define a corruption wish as the type of integrity wish that asks for less corruption. Economic research treats red tape and corruption as parts of one problem, because complex procedures create openings for bribery (Djankov et al. 2002; Guriev 2004). On this view, people who want less red tape should also want less corruption. The interviews also asked the opposite question, what AI should not change. Some people name law and government in their answer.

Neither of our two questions has been studied across many countries. Existing evidence comes mostly from single countries, single programs or experiments with hypothetical scenarios (Grimmelikhuijsen 2023; Jo et al. 2025; Miller and Keiser 2021).

We use a public release of 187,098 interviews that an AI interviewer held in late 2026 with users of Claude, an AI assistant made by Anthropic (Handa et al. 2026). Each interview asked nine open questions about how people use AI and what they want from it. The release includes each participant’s country, the interview language and tags. Tags are labels that the publisher attached to each interview to summarize what was said, for example that an answer is about official paperwork or about government. We call them the released tags. The interviews come from many countries, so countries can be compared. The sample is self-selected, so every result here is an association among these users.

The publisher’s own report already describes these interviews by world region (Handa et al. 2026). On government, it notes that the most common request was easier dealings with public offices, and that requests to reduce corruption and crime were more frequent in Latin America, sub-Saharan Africa, and South and Southeast Asia. This paper adds three things. First, we relate the answers to independent measures of how each country’s state is run, with controls, where the report compares regions. Second, we separate wishes for less red tape from wishes for less corruption, and we study how the two relate. Third, we add two subjects that are outside the report’s main findings: what people want kept in human hands in law and government, and how people use AI for official paperwork. Our six tests were specified before any model was run.

Stated formally, the two research questions are these.

- **RQ1, navigating the state with AI.** Where do people report using AI in their dealings with public authorities, and when does it fail?
- **RQ2, fix the office or replace the official.** How do wishes about government vary with the quality of public administration?

RQ1 is about people’s dealings with public authorities. The interviews did not ask about these dealings directly. The interview questions were general, for example about the last thing a person used AI for. Dealings with public authorities appear in the answers as stories about official paperwork. By official paperwork we mean official or legal documents, forms and procedures, such as tax returns, permits, visas and benefit claims. The released tag marks all paperwork stories, so our results on use are about official paperwork of any kind.

We measure paperwork and wishes with the released tags. Six tests were specified before any model was run. Additional planned analyses come from the same plan, and analyses specified after the results were seen are labeled exploratory.

The main findings are these. We emphasize the first three. Each of them goes against an expectation from earlier research or qualifies it. Most findings compare countries that differ on one country measure, such as control of corruption. Each finding states how much an outcome changes, in percentage points, when that country measure increases by one standard deviation.[1]

- **Friction and integrity wishes rarely come together.** Among tagged interviews with a government wish, an integrity wish is present in 13.0% of those with a friction wish and in 28.2% of those without. This contradicts our expectation that the two will go together, on the idea that red tape creates openings for bribery (Guriev 2004).
- **Wishes for less corruption differ with control of corruption. Wishes for less red tape do not clearly differ.** Among tagged interviews with a friction wish or an integrity wish, 37.7% have an integrity wish. The share with an integrity wish decreases by 5.8 points when control of corruption increases by one standard deviation [−9.2, −2.5] (Figure 2). Across countries with at least 200 such interviews, the share with an integrity wish ranges from 17.8% in interviews from Italy to 63.5% in interviews from Nigeria. An exploratory analysis suggests that the difference lies in corruption wishes. Among all tagged interviews with a government wish, the share with a corruption wish decreases by 4.7 points when control of corruption increases by one standard deviation [−6.8, −2.7], and the share with a friction wish shows no clear association with control of corruption (−0.1 points [−2.6, +2.4]; Figure 3 and Section 5.5).

[1] The standard deviation is the usual statistical measure of spread. We compute it for each country measure across the countries in our sample. To give a sense of its size: on control of corruption, Brazil and Spain are about one standard deviation apart. Numbers in brackets are 95% intervals.

- **AI use for official paperwork follows compliance burden only where online services are strong.** By the released tag, 8.1% of interviews report using AI for official paperwork. The share that report using AI for official paperwork increases by 0.50 points when compliance burden increases by one standard deviation, with an interval that includes zero [−0.02, +1.01]. This association appears only where online services are strong. Where online services are one standard deviation above their mean, the share increases by 0.89 points when compliance burden increases by one standard deviation [0.31, 1.47] (Figure 1). Where online services are one standard deviation below their mean, the share changes by −0.50 points [−1.32, 0.33].
- **Keeping government human.** Among interviews that answered the interview question about what AI should not change, 7.0% carry the tag for law and government. The share with this tag increases by 0.79 points when control of corruption increases by one standard deviation [+0.09, +1.48] (Section 5.4). An additional planned analysis points the same way (Section 5.5): among interviews with the tag, the share that give human control as the reason increases by 6.3 points when control of corruption increases by one standard deviation [+2.9, +9.7]. Separately, interviews with a government wish are 6.2 points less likely to carry a tag for wanting AI kept in a supporting role or under stricter rules. We find no sign that this 6.2-point gap differs with control of corruption.
- **Where AI help goes wrong.** Among tagged paperwork answers that were told as a time AI made something better or worse, the share of “worse” answers is 0.308 [0.301, 0.315], about three in ten. When tagged paperwork went wrong, the tag for false information is present in 61.7% of the interviews [60.3, 63.1], against 20.9% of all “worse” answers. In an exploratory comparison, the share of “worse” answers is 28.9% [28.0, 29.7] in high-income countries, against 34.9% [33.5, 36.3] in upper-middle-income countries and 34.3% [31.8, 36.6] in lower-middle-income countries.

Section 5 reports every estimate in full.

The paper makes two contributions, one on each question. The first concerns what people want from AI in government. Previous research on red tape and corruption treats the two as parts of one problem (Section 2.3). In what people ask of AI, they are two requests. The two kinds of wish rarely come together, and they differ across countries in different ways: wishes for less corruption are less frequent where corruption is better controlled, and wishes for less red tape do not clearly differ. Rothstein and Teorell (2008) contrast impartiality with efficiency as ideas of what makes government good. Our results show a similar divide in what people want from AI, between requests about integrity and requests about efficiency. Research on public attitudes to AI in government has mostly studied the acceptance of specific systems (Section 2.4). For that research, our results mean that “AI for government” is not one demand, and that the demand people make differs with how well corruption is controlled in their country.

The second contribution concerns use. Research on administrative burden and on intermediaries suggests that people seek help where the state asks more of them (Section 2.2). For AI assistants, we find this pattern only where online public services are strong. The result fits an assistant that adds to online public services, and it does not fit one that stands in for them. The released tag marks official paperwork of any kind, so this evidence is less direct than the evidence on wishes. The paper also describes how common such use is in these interviews, how often tagged paperwork answers describe a time AI made things worse, and what people want kept in human hands.

# 2 Related work and hypotheses

Two expectations from this literature frame the paper. The first comes from research on administrative burden and on intermediaries: people seek help where the state asks more of them, so an AI assistant should be used most where official procedures are heaviest (Section 2.2). The second comes from research on red tape and corruption: the two problems come together in previous literature, so people who want less of one should also want less of the other (Section 2.3). Hypotheses H1’a and H2’b state these two expectations. H1’b and H2’a concern how use and wishes differ between countries with different online services and control of corruption, and H3 and H4 concern what people want kept in human hands.

## 2.1 Generative AI in dealings with the state

Most work on AI in public administration studies tools that governments deploy (Zuiderwijk et al. 2021). Less is known about the tools that people themselves bring to their dealings with the state. Usage studies show that such tools have spread quickly. By July 2025, about one in ten adults worldwide used ChatGPT, according to Chatterji et al. (2025). Growth was faster in lower-income countries, and more than 70% of messages were unrelated to work. Studies of this kind classify conversations by broad topic. They do not single out dealings with public authorities.

Smaller studies look at people’s dealings with public authorities directly. An interview study of benefit applicants in the United States reports that LLM tools can ease traditional burdens and also introduce new ones (Jo et al. 2025). A second study analyzes chatbot conversations held by benefit recipients in the United Kingdom (Meers et al. 2026). Other work studies migrants’ perceptions of AI chatbots for public services in Finland (Hosseini 2025).

A recurring concern is accuracy. Legal and administrative rules differ between countries and change over time. Dahl et al. (2024) asked general-purpose LLMs specific, verifiable questions about court cases in the United States. The models answered incorrectly at least 58% of the time and often accepted false premises in the question. Wang and Suresh (2026) audit whether models infer the applicable country’s rules from the language of a question. An intermediary that is sometimes wrong can add to the burden it was meant to reduce. For this reason our first research question also asks when AI help fails.

These studies are small, limited to one country, or centered on the model. Dealings with the state differ from country to country: the rules, the procedures and how well public administration works all vary. A study in one country cannot show whether people’s use of AI differs with these conditions. To our knowledge, no cross-country study relates reported AI use for official paperwork to measures of compliance burden or online services. This paper is among the first to do so. It uses interviews from 81 countries to examine how the reported use of AI for official paperwork differs between countries with different characteristics, such as a higher or lower compliance burden and more or less developed online public services.

## 2.2 Administrative burden, red tape and intermediaries

Research on administrative burden describes the costs people bear when they deal with the state. Moynihan et al. (2015) separate three kinds: learning what applies, complying with requirements, and the psychological stress of the encounter. Herd and Moynihan (2018) argue that these burdens are not accidents of administration. Governments can raise or lower them, and so burdens help decide who gets access to rights and benefits. The costs fall unevenly across people (Christensen et al. 2020; Chudnovsky and Peeters 2021). An older literature studies the same problem from the side of rules. Bozeman (1993) defines red tape as rules that remain in force and impose a compliance burden without serving their purpose. Sunstein (2022) treats similar frictions, which he calls sludge, in private as well as public institutions.

People meet the state through front-line officials. Lipsky (1980) called these officials street-level bureaucrats and showed that they use discretion when they apply rules to individual cases. Information technology has moved many of these encounters to forms and portals. Bovens and Zouridis (2002) describe this as a shift from street-level to system-level bureaucracy, in which system analysts and software designers become the key actors. Digital self-service then moves administrative work to citizens (Madsen et al. 2022), and that work requires what Döring (2021) calls administrative literacy.

People rarely do this work alone. Paid and unpaid intermediaries, such as tax preparers, lawyers, agents and family members, carry part of it (Fredriksson 2014; Sambasivan et al. 2010). A general-purpose AI assistant can take the same role: it can explain a rule, draft a letter or check a form.

This literature motivates our first two hypotheses. If an AI assistant works as an intermediary, people should turn to it more often where the state asks more work of them. Where official procedures take more steps and more time, more people have a reason to seek help.

**H1’a (burden).** Use of AI for official paperwork is more common where compliance burden is higher.

An assistant can help most when the procedure itself can be completed online. The association in H1’a should therefore be stronger where online public services are more developed.

**H1’b (e-government).** The association between the use of AI for official paperwork and compliance burden is stronger where online public services are more developed.

Together, the two hypotheses ask whether an AI assistant makes up for a state that is hard to deal with, or adds to a state whose services are already online.

## 2.3 Corruption, red tape and the quality of government

Economists have long linked red tape and corruption. Shleifer and Vishny (1993) argue that the structure of government institutions shapes the level of corruption, and that corruption is highest where governments do not control their own agencies. Djankov et al. (2002) and Guriev (2004) develop the idea that complex procedures create opportunities for bribery. On this view the two problems come together. Where procedures are heavy, corruption should be common, and people who complain about one should also complain about the other.

A second strand asks what makes government good. Rothstein and Teorell (2008) define the quality of government as impartiality in the exercise of public authority, and they contrast this definition with democracy, the rule of law and efficiency. We read the two kinds of wish along this contrast: an integrity wish is about how fairly public power is used, and a friction wish is about how efficiently public services work. The measure we use from this strand is control of corruption, from the Worldwide Governance Indicators. It measures perceptions of how far public power is used for private gain. It combines household surveys, firm surveys and expert assessments into one estimate for each country (World Bank 2026). It is about corruption directly and does not depend on a single source. A second corruption index, from the Varieties of Democracy (V-Dem) project (Coppedge et al. 2026), serves as a robustness check (Section 4.4). Both indices describe a country as a whole, and not the experience of the people interviewed.

Technology is often presented as a remedy. E-government has been promoted as a way to increase transparency and reduce corruption (Bertot et al. 2010). AI is now proposed as an anti-corruption tool, and Köbis et al. (2022) review such tools and the societal and technical challenges they face. The publisher’s report on the interviews we use notes that requests for AI to reduce corruption and crime were more frequent in Latin America, sub-Saharan Africa, and South and Southeast Asia (Handa et al. 2026). The report describes this pattern by region. It does not relate wishes to any measure of how the state works, and the release contains no such measure. We chose the country indicators and constructed the measures of wishes ourselves, on the basis of the theory reviewed in this section. First, we relate wishes to the country indicators described above, with controls. Second, we define two kinds of wish that follow the distinction between red tape and corruption, friction wishes and integrity wishes, and we build them from the released tags.

Two hypotheses follow. They are about two different comparisons. The first compares countries and is about the mix of wishes. People should ask AI to change the problems that they meet or hear about where they live. Our reasoning is that slow and complicated procedures can be a problem in any country, including countries where corruption is rare, while corruption is a widespread problem only in some countries. Where control of corruption is lower, wishes about corruption should therefore make up a larger share of the wishes about government. Where control of corruption is higher, a larger share of these wishes should be about slow and complicated procedures. The regional pattern in the publisher’s report points the same way.

**H2’a (mix).** Integrity wishes are a smaller share of government wishes where control of corruption is higher.

The second hypothesis compares people in the same country. It asks whether a person who has one kind of wish more often also has the other. It comes from the idea, described above, that complex procedures create opportunities for bribery. Djankov et al. (2002) call this the tollbooth view: on this view, regulation is pursued for the benefit of politicians and officials. If heavy procedures are occasions for bribes, a person who wants less red tape should more often also want less corruption. This link runs through bribery, so it should be weaker where control of corruption is higher.

**H2’b (tollbooth).** Friction wishes go with integrity wishes, and less so where control of corruption is higher.

The two hypotheses fit together. Where control of corruption is lower, integrity wishes should be a larger share of wishes (H2’a), and a person with a friction wish should more often also have an integrity wish (H2’b). Where control of corruption is higher, friction wishes should still be present, but they should more often come without an integrity wish.

## 2.4 Public attitudes to algorithms and AI in government

A large literature asks when people accept decisions that are made or supported by algorithms. Dietvorst et al. (2015) show that people lose confidence in an algorithm faster than in a human after seeing each make the same mistake. In the public sector, acceptance depends on the task and on how the system is presented. In one survey, citizens preferred AI for general public services and humans for specific services (Gesk and Leyer 2022). Survey experiments examine how transparency, fairness and trust enter these judgments (Grimmelikhuijsen 2023; Miller and Keiser 2021). In an experiment about permit applications, acceptance was higher when a human stayed involved in the decision (Horvath et al. 2023).

HCI and CSCW research has studied the same question from inside public agencies. Veale et al. (2018) interviewed public-sector practitioners who build decision-support systems in five countries. They found a gap between the constraints these practitioners work under and the fairness tools that research offers. Alkhatib and Bernstein (2019) argue that an algorithm, unlike a street-level bureaucrat, cannot refine a policy when it meets a case the policy did not foresee, and that people therefore need ways to contest its decisions. Ammitzbøll Flügge et al. (2021) examine AI in bureaucratic decision-making from the perspective of caseworkers.

This work studies how people react to specific systems that researchers describe to them, usually in one country. It says little about what people want AI to change in government when they are asked an open question, or about how such wishes differ between countries.

This literature motivates two hypotheses about what people want to keep in human hands. Both rest on the same reasoning, but they use different interview questions and make different comparisons. In the experiment of Horvath et al. (2023), acceptance was higher when a human stayed involved in the decision. Our reasoning is that people have more reason to protect institutions that work well, and so to limit what they hand over to AI. The first hypothesis uses the interview question about what AI should not change, and it compares countries. The wish to keep law and government as they are should be more common where control of corruption is higher.

**H3 (bounded delegation).** Wanting law and government kept as they are is more common where control of corruption is higher.

The next hypothesis uses the interview question about what AI should change. It compares people in the same country who want AI to change government with people who do not, and it asks how the difference between them varies with control of corruption. The same reasoning applies. Where control of corruption is higher, a person who wants AI to change government has more reason to want AI to assist officials and not to replace them. Where control of corruption is lower, officials can be part of the problem that the person wants AI to fix, and there is less reason to ask that AI stay in a supporting role.

**H4 (supporting role).** The link between a government wish and wanting AI kept in a supporting role or under stricter rules is more positive where control of corruption is higher.

## 2.5 What has not been studied

Three things have not been studied in the research reviewed above.

First, how people use AI in their own dealings with the state has not been compared across countries. Usage studies classify conversations by broad topic and do not single out dealings with public authorities. Studies of the encounter itself are small, limited to one country, or centered on the model (Section 2.1). It is therefore not known whether people use AI most where official procedures are heaviest, as research on intermediaries would suggest (Section 2.2).

Second, people have not been asked openly what they want AI to change in government. Research on attitudes tests how people react to specific systems that researchers describe to them, usually in one country (Section 2.4). It does not record what people would ask for in their own words, or what they would want left unchanged.

Third, research on corruption and the quality of government has not been connected to either question (Section 2.3). It is not known whether what people ask of AI in government differs with how well the state is run. Nor is it known whether people who want less red tape also want less corruption, as the tollbooth view would suggest.

A public release of interviews now makes it possible to study these questions (Handa et al. 2026; designed, conducted and published by Anthropic). The interviews were not designed to study government. They do, however, put the same open questions to people in many countries, and some of the answers are about government and about dealings with public authorities. This paper is a secondary analysis of those answers (Section 3.1).

# 3 Data and setting

## 3.1 The interviews

The data are the public interviews from Anthropic’s “Your thoughts on AI” study (Handa et al. 2026). An AI interviewer held 490,074 interviews with Claude users between September 29 and October 7, 2026. The 187,098 interviews whose participants agreed to publication were released on December 10, 2026, under a CC BY 4.0 license. Interviews led by an AI make open-ended data collection possible at a scale that human interviewers cannot reach (Geiecke and Jaravel 2026). A first secondary analysis of this release compares daily and occasional users among English-language interviews (Smirnov 2026).

Each interview follows nine main questions, with follow-up questions that adapt to the answers. The questions cover the last thing the person used AI for, their most memorable moment with AI, a time AI made something better, a time it made something worse, uses they avoid or feel uneasy about, what they would like AI to help change, what they would not want AI to change, what they want from Anthropic, and anything else. We refer to the first four as the last-use, memorable, “better” and “worse” questions, to the sixth as the change question and to the seventh as the keep question. The change question names work, school, healthcare and government as examples. Levels of government wishes are therefore not interpretable, and we compare differences across countries instead.

Each record holds an interview ID, a country code, a language code (82 languages), the turns in the original language, content warnings and tags. Tags are labels that summarize what a participant said. They are grouped in lists under each question, for example a list for the part of life a person would like changed and a list for the kind of change wanted. Anthropic assigned the tags after reading the whole interview, and marked one tag in each list as the main one. When a participant gave no “better” or “worse” answer but the memorable moment fitted, the memorable moment was also tagged as that answer.

## 3.2 Country measures

Table 1 lists the country measures. Continuous measures are standardized across the countries of the main sample (Section 3.3), so one unit is one standard deviation.

**Table 1. Country measures.**

| Construct | Measure | Source and year |
| --- | --- | --- |
| Compliance burden | Mean of two z-scores: time to comply with taxes (hours) and number of start-up procedures | World Bank Doing Business, 2019 (World Bank 2020) |
| Control of corruption | Control of corruption estimate | Worldwide Governance Indicators, latest non-missing year 2022 to 2025 |
| Online services | Online Service Index, with the Human Capital and Telecommunication Infrastructure indices as controls | UN E-Government Survey 2024 (United Nations 2024) |
| Controls | Log GDP per capita (PPP), internet use, log usage-per-capita index, country share of software last-use answers, World Bank region | World Bank; Anthropic Economic Index, mean of April and May 2026 (Massenkoff et al. 2026); the interviews |

To show what one standard deviation means, we give its size on the original scale of each measure in our 81 countries. Control of corruption is recorded in units of a standard normal distribution, from about −2.5 to 2.5, and higher values mean better control (World Bank 2026). One standard deviation is 1.02 points, which is about the distance between Brazil (−0.38) and Spain (0.65). The Online Service Index runs from 0 to 1. One standard deviation is 0.17, which is about the distance between Italy (0.76) and Germany (0.92). Compliance burden is the mean of two standardized components, whose standard deviations are 200 hours for the time to comply with taxes and 2.8 for the number of start-up procedures. One standard deviation of compliance burden is about the distance between the United Kingdom (114 hours and 4 procedures) and Italy (238 hours and 7 procedures).

Doing Business was discontinued in 2021 after data irregularities. We use its 2019 values and report a check with the 2015 to 2019 mean (Section 5.7).

## 3.3 Samples

The country panel has 149 countries. It excludes 7 interviews with no country code and 299 in pooled groups. The main sample is the 82 countries with at least 200 interviews. All covariates exist for 81 of them. Taiwan (1,470 interviews) is absent from the World Bank and UN files and drops from every model.

Each hypothesis has its own denominator, set in the plan. For example, paperwork use is modeled among interviews that answered the last-use or the “better” question (179,838 interviews in 81 countries).

# 4 Methods

## 4.1 Kinds of analysis

The analysis plan was written and committed on December 14, 2026, before any outcome was modeled. It fixes six hypotheses, one test coefficient for each, the estimators, the samples and the robustness checks. P-values are two-sided. A hypothesis is “supported” only if the test coefficient has the predicted sign and $p < 0.05$. We call this outcome the plan verdict. The plan applies this rule to p-values adjusted for six tests. The adjusted values give the same verdicts and are in Appendix A.

Two later documents specify further analyses. The first was written on December 21, 2026, after the results of the six tests were seen, and the second on December 22, 2026. Each was committed before its models were run. The analyses in these two documents are exploratory. They are not among the six tests, and they are labeled exploratory wherever they appear.

## 4.2 Hypotheses

Table 2 shows how each hypothesis from Section 2 is tested with the released tags. Section 4.3 gives the tags behind each outcome. The test coefficient is the term in the model whose sign tests the hypothesis.

**Table 2. The test of each hypothesis, as specified in the analysis plan.**

| Hypothesis | Outcome and sample | Test coefficient | Predicted sign |
| --- | --- | --- | --- |
| H1’a Burden | Paperwork use (last-use or “better” answer), among interviews that answered either question | Compliance burden | + |
| H1’b E-government | Same | Compliance burden × online services | + |
| H2’a Mix | Integrity wish, among interviews with a government friction or integrity wish | Control of corruption | − |
| H2’b Tollbooth | Integrity wish, among interviews with a government wish | Friction wish × control of corruption; the friction wish term must also be positive | − |
| H3 Bounded delegation | Keep law and government, among interviews that answered the keep question | Control of corruption | + |
| H4 Supporting role | Supporting role or stricter rules, among interviews that answered the change question | Government wish × control of corruption | + |

The plan also lists descriptive analyses with no tests. The main one compares how often paperwork appears under the “better”, “worse” and last-use questions.

## 4.3 Outcomes

This section uses labels of two origins. The released tags were generated by Anthropic and came with the interviews (Section 3.1). The outcomes built from them are ours. We defined each outcome as one released tag or as a combination of released tags, and we chose its name. The friction wish and the integrity wish, for example, are our groupings of several released tags.

Interview flags were built from the released tags by exact match on question, list and path. Table 3 lists each outcome, the interview question it comes from and the released tags that it uses.

**Table 3. Outcomes built from the released tags. An interview has an outcome when its answer to the interview question in the second column carries a released tag in the third column. Tag names are quoted as released, and Section 3.1 describes the interview questions.**

| Outcome (our name) | Interview question | Released tag on the answer |
| --- | --- | --- |
| Paperwork use | Last-use question or “better” question | “Legal and official paperwork” |
| Paperwork, any question | Last-use, memorable, “better” or “worse” question | “Legal and official paperwork” |
| Government wish | Change question | “Government and politics” |
| Friction wish | Change question | Any of “Less paperwork”, “Faster, cheaper service”, “Modernized systems” and “Clearer rules and systems” |
| Integrity wish | Change question | “Less corruption” or “Less concentrated power” |
| Corruption wish | Change question | “Less corruption” |
| Keep law and government | Keep question | “Law and government” |
| Supporting role or stricter rules | Change question | “AI kept in a supporting role” or “Stricter rules on AI” |

The paperwork tag marks any story about official or legal paperwork. It does not say whether the story is the person’s own matter with a public authority, a matter with a private party, or work done for clients. The tag lists are not linked to each other. A government friction wish is therefore an approximation: the interview has a government wish and a friction tag, which may refer to another part of life. The test of H2’a compares the two kinds of wish with each other, among interviews with a friction or an integrity wish. It does not compare how many interviews mention government at all, because the interview question about change names government as an example. A robustness check addresses the limit that the tag lists are not linked. Anthropic marked one tag in each list as the main one (Section 3.1). The check counts a wish only when the government tag and the friction or integrity tag are both main tags, so the two tags are more likely to describe the same wish. The result for H2’a holds in this check (Section 5.7).

## 4.4 Estimators

Each test is estimated three ways. Table 4 lists the three estimators, with the main strength and the main limit of each.

**Table 4. The three estimators, with the main strength and the main limit of each.**

| Estimator | What it is | Strength | Limit |
| --- | --- | --- | --- |
| E1 (main for H1’a, H1’b, H2’a and H3) | Multilevel logit on interviews, with a random intercept for each country, the country measures, country controls and interview controls (language fixed effects, a software last-use flag and log participant words) | Uses every interview, adjusts for differences between interviews, and allows interviews from one country to be alike | Assumes that the remaining differences between countries follow a normal distribution and are unrelated to the country measures |
| E2 | Fractional logit on country shares, with one observation per country, weighted by the number of interviews, and HC3 errors | Works at the level where the country measures vary, and assumes nothing about how interviews within a country relate | Cannot adjust for differences between interviews, and has only one observation per country (81 in the main models), so its intervals are usually wider |
| E3 | Linear probability model on interviews, with the same controls as E1 and errors clustered by country | Its coefficients are percentage points, and it assumes nothing about the distribution of country differences | A straight line can fit poorly when an outcome is rare |

E2 and E3 check that a result does not depend on the choice of model: they use the same data and the same measures as E1. Section 5.7 summarizes what they show, and Appendix A gives their estimates.

E1 is the following model.

$$\operatorname{logit}\left[\Pr(y_{ic} = 1)\right] = \alpha + \beta x_c + \gamma^\top C_c + \delta^\top Z_i + u_c, \qquad u_c \sim N(0, \sigma_u^2)$$

Here $y$ is the outcome of interview $i$ in country $c$, and $x$ is the country measure named in Table 2, standardized across countries. $C$ holds the country controls in Table 1, including the region dummies, and $Z$ holds the interview controls. The term $u$ is a random intercept for each country. The test coefficient for H1’a, H2’a and H3 is $\beta$. For H1’b the model also includes the online services index, its product with compliance burden, and the two control indices in Table 1, and the test coefficient is the coefficient on the product.

For H2’b and H4, which relate two answers within an interview, the main estimate is a logit with country fixed effects and errors clustered by country.

$$\operatorname{logit}\left[\Pr(y_{ic} = 1)\right] = \alpha_c + \theta_1 w_{ic} + \theta_2 (w_{ic} \times x_c) + \delta^\top Z_i$$

Here $\alpha$ is a fixed effect for each country, $w$ marks an interview with a friction wish (H2’b) or with a government wish (H4), and $x$ is control of corruption. The country fixed effects absorb the main term of control of corruption. The test coefficient is $\theta_2$, and for H2’b the plan also requires $\theta_1$ to be positive. For H4, Z holds the same interview controls as in E1. For H2’b, Z holds the number of tags on the interview’s answer about change and log participant words. For these two tests, E2 is a country-level regression of each country’s log odds ratio on control of corruption, and E3 is a linear probability model with country fixed effects.

Estimates are reported as average marginal effects (AME): the change in the probability of the outcome, in percentage points, when a country measure increases by one standard deviation, with 95% intervals. AMEs are associations. Interaction tests are reported as logit coefficients.

The plan lists further variants of each model under the heading of robustness. There are 17 variants in all: 16 apply to H1’a and H1’b, and 15 to the other four hypotheses. We use them for two purposes, and we report them for the three supported hypotheses. Three variants are robustness checks, because they change only how something is measured. The first counts only the tag that Anthropic marked as the main one in each list, and it applies to all six hypotheses. The second replaces control of corruption with V-Dem’s corruption index, and it applies to the four hypotheses that use control of corruption (H2’a, H2’b, H3 and H4). The third replaces the 2019 burden measure with its 2015 to 2019 mean, and it applies to the two burden hypotheses (H1’a and H1’b). Section 5.7 reports the robustness checks. The other 14 variants show where an association comes from (Section 5.6). Thirteen of them re-estimate the model on part of the data: English interviews only, without the United States, without software last-use interviews, without possible VPN users, countries with at least 500 interviews, the burden models without the United Arab Emirates, Saudi Arabia and Azerbaijan, and leaving out one region at a time. When the estimate changes little without a group of interviews or countries, the association does not depend on that group. When it changes much, that group carries the association. These re-estimations use fewer interviews or countries than the main model, so we compare the size of the estimates and do not read a wider interval as a failed check. The last variant drops the region dummies. The main model compares countries within the same region, and this variant also compares countries across regions. It has fewer controls than the main model, so we do not treat it as an equally good estimate. The plan sets no pass rule for any variant.

# 5 Results

Section 5.1 gives an overview of the six tests. Sections 5.2 to 5.4 report the results by hypothesis. Section 5.5 reports additional planned analyses, and exploratory analyses that were specified after these results were seen. Section 5.6 shows where the associations come from, with re-estimations on part of the data. Section 5.7 summarizes the other two estimators and reports the robustness checks. All estimates are associations among Claude users who chose to be interviewed and to publish.

## 5.1 Overview of the six tests

Table 5 gives the six tests. Three hypotheses are supported and three are not. Every model covers 81 countries.

**Table 5. The six tests. AME is the average marginal effect: the change in the outcome, in percentage points (pp), when the measure increases by one standard deviation.**

| Hypothesis | Test and estimator | Predicted | Estimate [95% CI] | p | Plan verdict |
| --- | --- | --- | --- | --- | --- |
| H1’a Burden | Compliance burden, E1 | + | coef 0.067 [−0.001, 0.135]; AME +0.50 pp [−0.02, +1.01] | .052 | Not supported |
| H1’b E-government | Compliance burden × online services, E1 | + | coef 0.095 [0.028, 0.162] | .006 | Supported |
| H2’a Mix | Control of corruption, E1 | − | coef −0.266; AME −5.8 pp [−9.2, −2.5] | <.001 | Supported |
| H2’b Tollbooth | Friction wish × control of corruption, logit with country fixed effects | −, with a positive friction wish term | coef −0.155 [−0.284, −0.025]; friction wish term −0.96 | .019 | Not supported (premise reversed) |
| H3 Bounded delegation | Control of corruption, E1 | + | coef 0.121; AME +0.79 pp [+0.09, +1.48] | .027 | Supported |
| H4 Supporting role | Government wish × control of corruption, logit with country fixed effects | + | coef 0.012 [−0.036, 0.061] | .62 | Not supported |

## 5.2 Use of AI for official paperwork (H1’a, H1’b)

Tagged paperwork use appears in 8.1% of interviews. Tagged paperwork use is weakly more common where compliance burden is higher, but p is not below 0.05, so H1’a is not supported. When compliance burden increases by one standard deviation, tagged paperwork use increases by 0.50 pp [−0.02, +1.01] ($p = .052$).

H1’b is supported: the association between tagged paperwork use and compliance burden appears only where online services are strong (Figure 1). When compliance burden increases by one standard deviation, tagged paperwork use changes by −0.50 pp [−1.32, 0.33] where the online services index is one standard deviation below its mean, by +0.17 pp at the mean, and by +0.89 pp [0.31, 1.47] where the online services index is one standard deviation above. Use does not follow compliance burden everywhere, as the intermediary expectation suggests (Section 2.2). It follows compliance burden only where online services are strong.

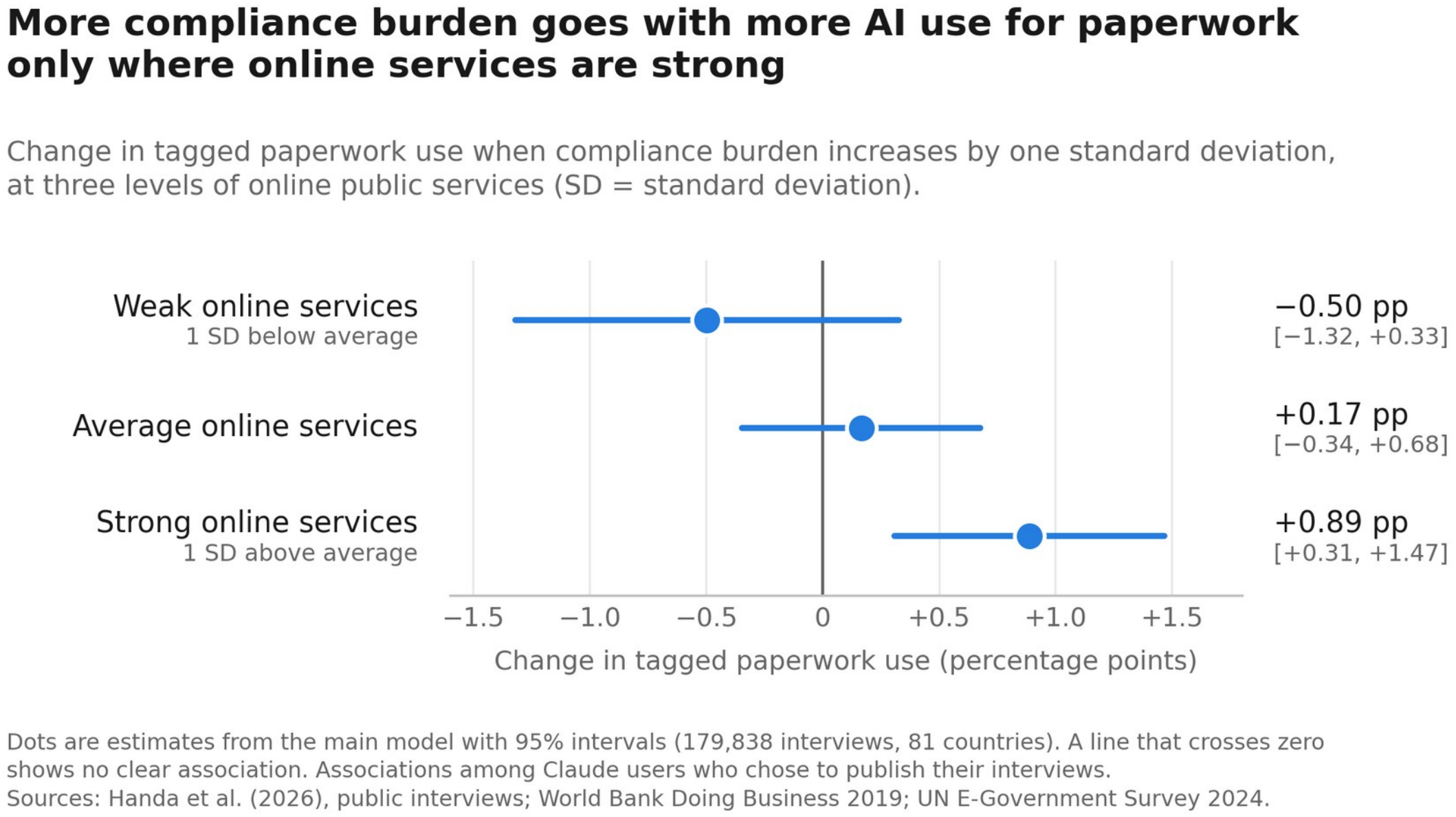

Figure 1. Compliance burden and tagged paperwork use at three levels of online services. Each dot is the change in the share of interviews with tagged paperwork use, in pp, when compliance burden increases by one standard deviation, with its 95% interval. The three estimates set the online services index to one standard deviation below its mean, to its mean, and to one standard deviation above its mean. They come from the main model of H1’b (179,838 interviews in 81 countries). An interval that includes zero shows no clear association. The estimates describe Claude users who chose to publish their interviews, not national populations.

Section 5.5 describes how tagged paperwork use turned out.

## 5.3 What people want AI to change in government (H2’a, H2’b)

Two quotations from the interviews illustrate the two kinds of wish. The first comes from an interview with an integrity wish, and the second from an interview with a friction wish.

> “there are lot of corrupt politicians that are stealing the money for the people”
>
> “All the buerorcratic paperwork and the unnecesary walkarounds are useless”

**The mix of government wishes (H2’a)**

H2’a is supported and is the most stable of the six results (Figure 2; Sections 5.6 and 5.7). Among interviews with a government friction or integrity wish, 37.7% carry an integrity wish. The share with an integrity wish decreases by 5.8 pp when control of corruption increases by one standard deviation [−9.2, −2.5].

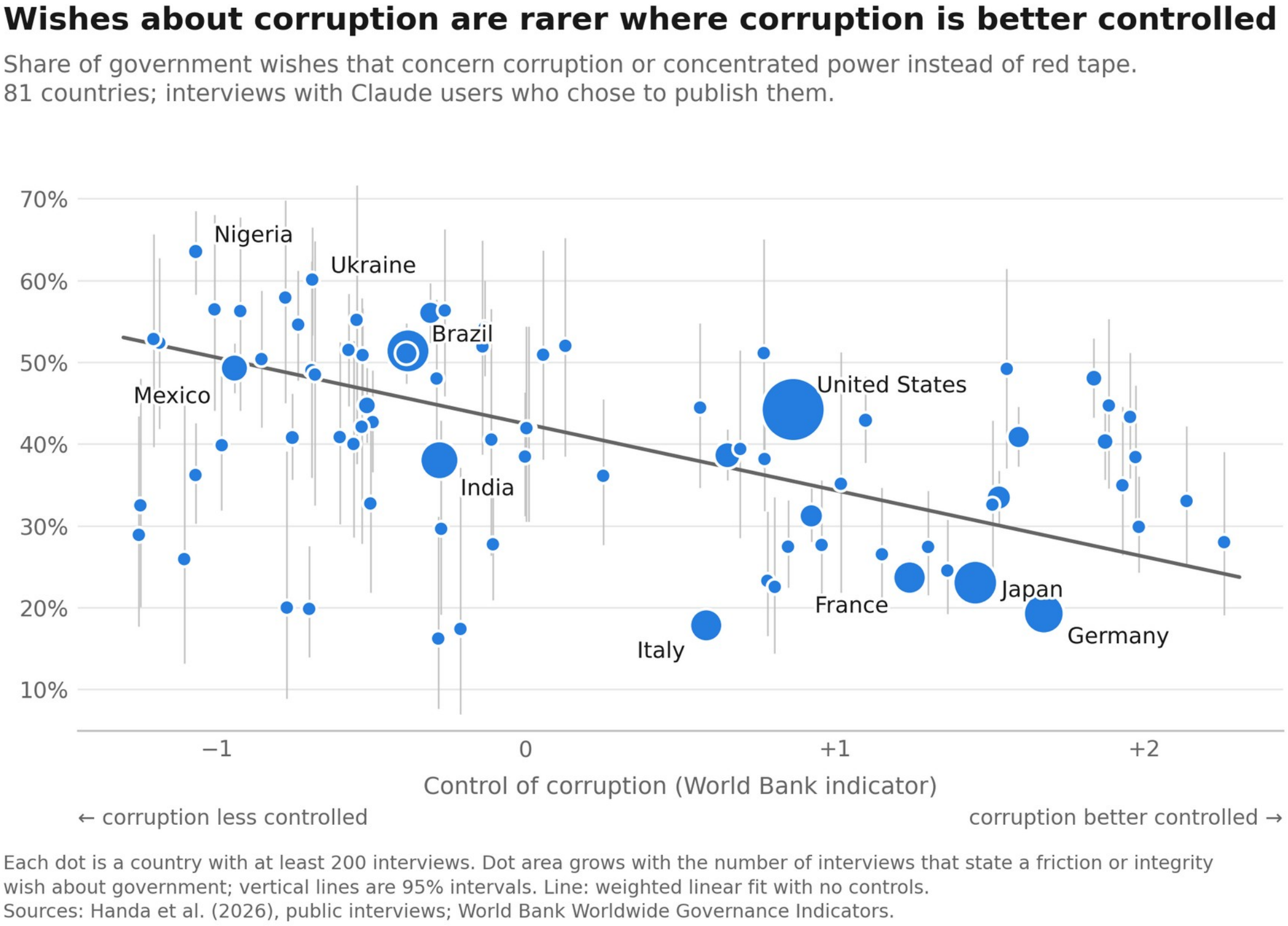

Figure 2. Control of corruption and the mix of government wishes, by country. Each dot is one of the 81 countries with at least 200 interviews. The vertical axis is the outcome of the test of H2’a: among interviews with a government friction or integrity wish, the share with an integrity wish (less corruption or less concentrated power). Dot area grows with the number of such interviews, and vertical lines are 95% intervals. The line is a weighted linear fit with no controls; in the adjusted model the share decreases by 5.8 pp when control of corruption increases by one standard deviation (Table 5). Labels mark the eight countries with the most such interviews and the two highest shares among countries with at least 200. The dots describe Claude users who chose to publish their interviews, not national populations.

Section 5.5 gives a three-way split of this result and the country and regional shares behind Figure 2.

The test of H2’a compares the two kinds of wish with each other. Its sample is therefore only the interviews with a friction wish, an integrity wish or both (32,081 of the 55,284 interviews with a government wish). As a check on this choice, exploratory analyses take each kind of wish as its own outcome among all 55,284 interviews. Their results are generally consistent with the test: where corruption is better controlled, people less often wish for less corruption, and they do not clearly more often wish for less red tape (Figure 3; Section 5.5, Table 6).

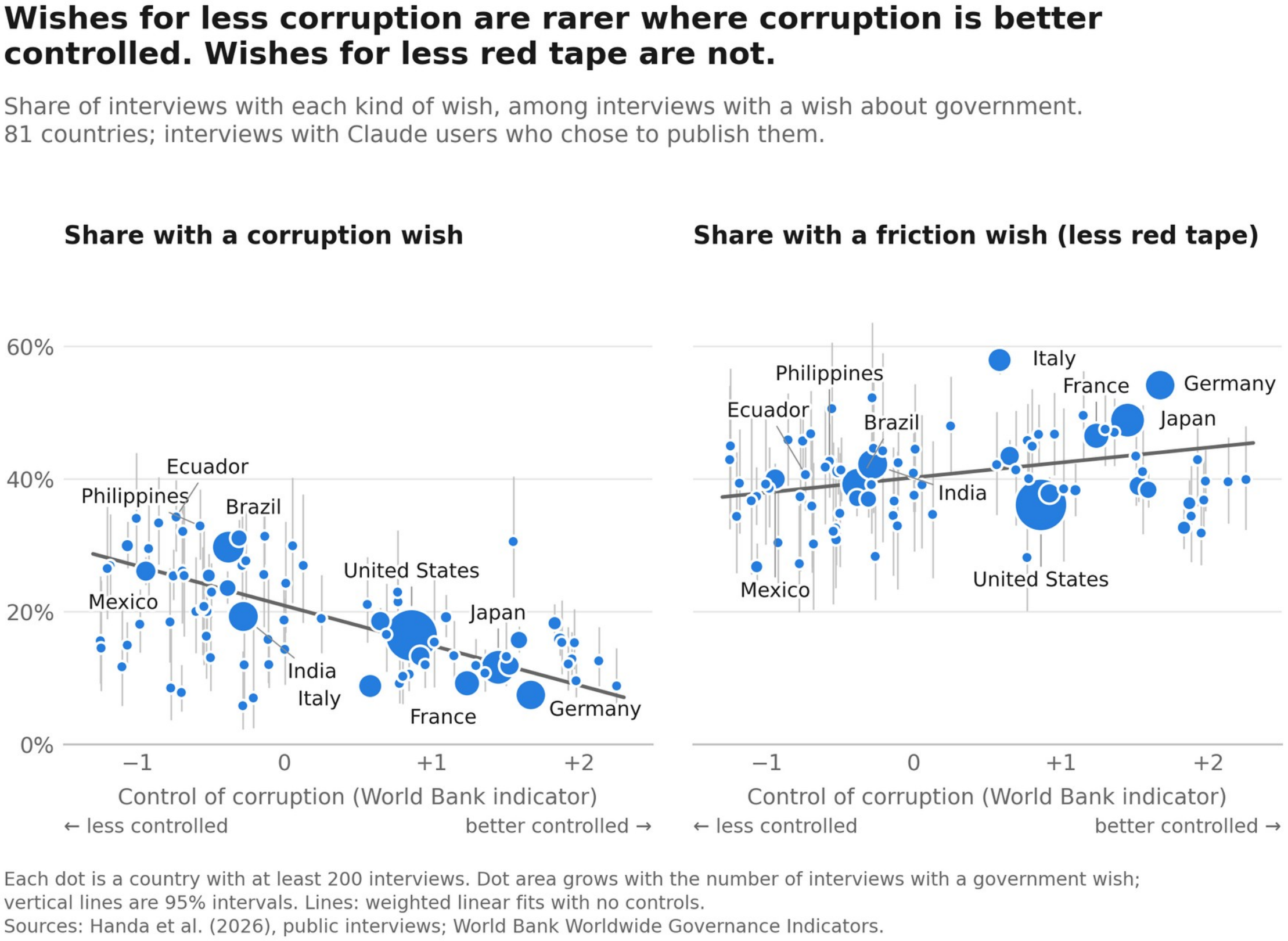

Figure 3. Control of corruption and the two kinds of wish taken separately, by country (exploratory). Each dot is one of the 81 countries in the models. The vertical axes are the share with a corruption wish (left) and the share with a friction wish (right), among interviews with a government wish. Dot area grows with the number of such interviews, and vertical lines are 95% intervals. The lines are weighted linear fits with no controls. Without controls, the share with a friction wish is slightly higher where control of corruption is higher. In the adjusted models, the share with a corruption wish decreases by 4.7 pp when control of corruption increases by one standard deviation [−6.8, −2.7], and the share with a friction wish changes by −0.1 pp [−2.6, +2.4] (Table 6). Labels mark the eight countries with the most such interviews and the two highest shares with a corruption wish among countries with at least 200. The dots describe Claude users who chose to publish their interviews, not national populations.

### The two kinds of wish do not come together (H2’b)

The tollbooth view predicts that friction wishes go with integrity wishes (Section 2.3). They do not. Among interviews with a government wish, an integrity wish is present in 13.0% of those with a friction wish and in 28.2% of those without (logit coefficient −0.96). H2’b is therefore not supported. In fact, its premise is reversed. H2’b has a second part: the link between the two kinds of wish should be weaker where control of corruption is higher. The coefficient for this part is negative, as predicted ($p = .019$). But the plan counts H2’b as supported only when both parts hold, and the first part does not.

One possible reason is that an answer does not show every wish a person has. The tags may record only some of the wishes in an answer, and people may name only the wishes that matter most to them. In both cases, an interview with a friction wish would less often show an integrity wish. A comparison from the plan suggests that this is part of the reason and not all of it (Section 5.5). The comparison uses wishes about an unrelated subject, health and science. If the way answers show wishes were the whole reason, a friction wish would go with fewer wishes about health and science just as much as with fewer integrity wishes. It does not. The logit coefficient is −0.66 for wishes about health and science and −0.96 for integrity wishes, and the difference of 0.30 is statistically significant ($p < .001$). So even compared with an unrelated wish, friction and integrity wishes come together less often. The tollbooth view predicts that they come together more often.

## 5.4 What people want kept in human hands (H3, H4)

### Keeping law and government as they are (H3)

H3 is supported but fragile (Figure 4). The law-and-government keep tag appears in 7.0% of keep answers. Its share increases by 0.79 pp when control of corruption increases by one standard deviation [+0.09, +1.48]. Section 5.5 reports the shares by region and income group, and an additional planned analysis of the reasons people give.

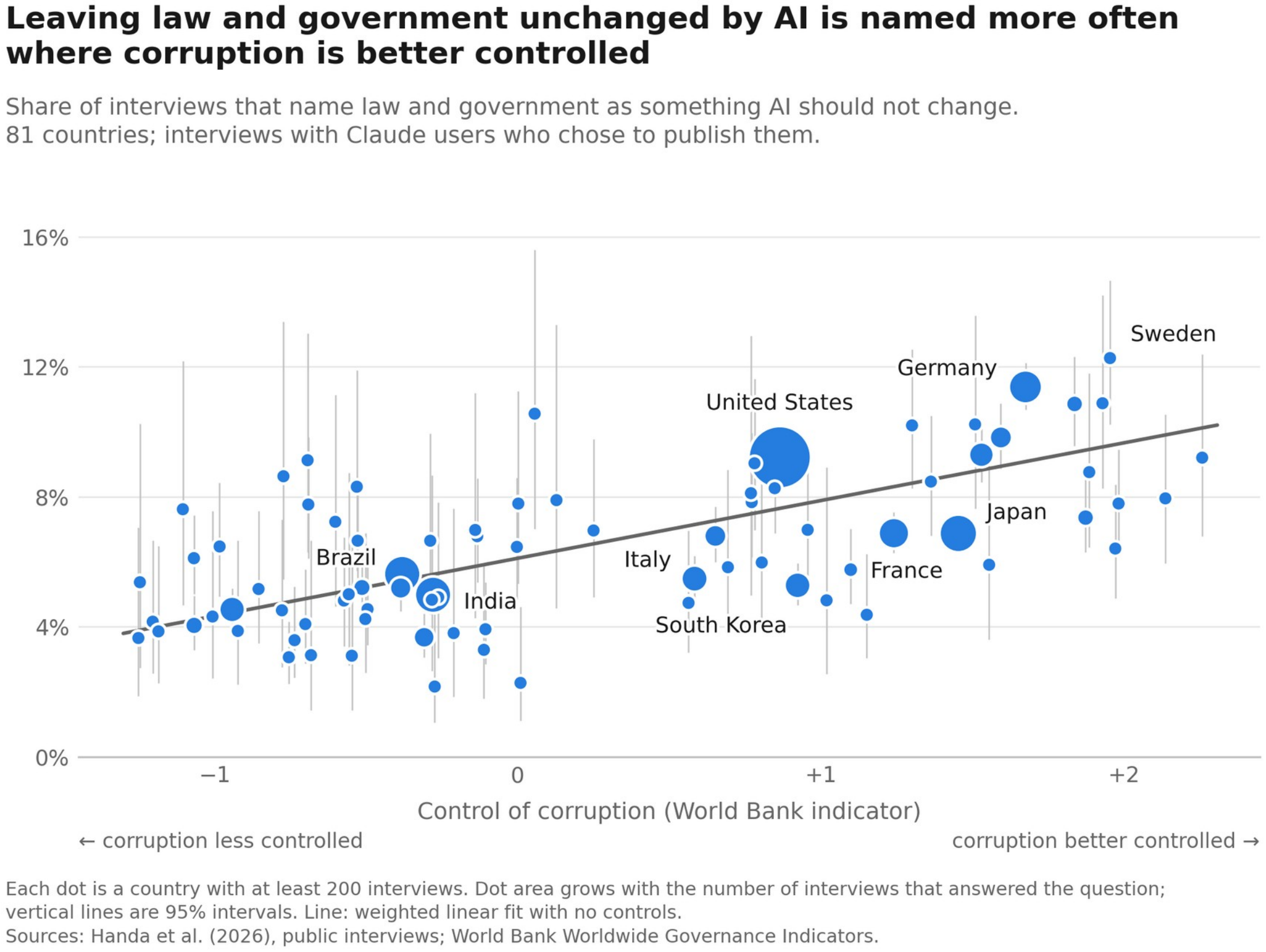

Figure 4. Control of corruption and the share of interviews that name law and government as something AI should not change, by country. Each dot is one of the 81 countries in the models. The vertical axis is the outcome of the test of H3: the share with the law-and-government tag among interviews that answered the interview question about what AI should not change. Dot area grows with the number of such interviews, and vertical lines are 95% intervals. The line is a weighted linear fit with no controls; in the adjusted model the share increases by 0.79 pp when control of corruption increases by one standard deviation (Table 5). Labels mark the eight countries with the most such interviews and the two highest shares among countries with at least 200. Germany is in both groups. The dots describe Claude users who chose to publish their interviews, not national populations.

#### A supporting role for AI (H4)

H4 is not supported. The interaction is 0.012 [−0.036, 0.061], $p = .62$. Interviews with a government wish are 6.2 pp less likely to carry a supporting-role or stricter-rules tag, and this gap does not vary with control of corruption. The measure is also indirect. The tags for a supporting role and for stricter rules can refer to any part of life, and the tag lists are not linked to each other (Section 4.3). We therefore cannot tell whether a person with these tags means AI in government.

## 5.5 Descriptive and exploratory analyses

This section has two parts. The additional planned analyses come from the plan and test no hypothesis. The exploratory analyses were specified after the results of the six tests were seen. Where an analysis concerns one of the six tests, we say whether it is consistent with the result of that test. The two analyses on how paperwork use turned out do not concern any of the six tests. All estimates in this section come from the main model, E1. Two other estimators check that a result does not depend on the choice of model: E2 uses one observation per country, and E3 is a linear probability model (Section 4.4). Here we say only whether they agree with E1, and Appendix A gives their estimates (Table A3).

### Additional planned analyses

#### Value and risk in tagged paperwork (descriptive)

The tests in Section 5.2 are about how often people use AI for paperwork. This analysis describes how that use turned out: whether paperwork is told as a good or a bad experience, and what went wrong when it was bad. Tagged paperwork is over-represented among “better” answers. Its share among “better” answers is 1.45 times its share among last-use answers [1.41, 1.49]. In other words, paperwork comes up more often when people recall a time AI helped than when they report their latest use. The harm share is the share of “worse” answers among tagged paperwork answers given under the “better” or the “worse” question. It is 0.308 [0.301, 0.315], about three in ten.

When tagged paperwork went wrong, the released tags point to wrong information. “False information” is tagged in 61.7% [60.3, 63.1] of “worse” paperwork interviews, against 20.9% of all “worse” answers. One participant put it this way.

> “Once I asked about a visa information. But it gave wrong information.”

#### A three-way split of government wishes

The test of H2’a puts two groups together: interviews with only an integrity wish, and interviews with both kinds of wish. This analysis separates them, to show where the shift lies. When control of corruption increases by one standard deviation, the share with only friction wishes increases by 5.8 pp [+2.5, +9.2], the share with only integrity wishes decreases by 3.8 pp [−6.8, −0.9], and the share with both decreases by 1.9 pp [−3.0, −0.7]. E2 and E3 give the same signs. Where corruption is better controlled, fewer interviews have only an integrity wish, fewer have both kinds, and more have only a friction wish. The increase in the share with only friction wishes mirrors the decrease in the share with an integrity wish. This is consistent with the result for H2’a, and it shows that the decrease comes from both groups that the test puts together.

### Does the tagging explain the result for H2’b? A check on H2’b with an unrelated wish

The gap between friction and integrity wishes in H2’b could come from the tags themselves. The tags may not record every wish in an answer, so tags in the same list may compete. This analysis from the plan measures how much of the gap such competition could explain. It repeats the model of H2’b with an unrelated wish in place of the integrity wish: the released tag “Better health and science”. Among interviews with a government wish, a friction wish also goes with a lower probability of this tag (logit coefficient −0.66, $p < .001$), so tags do compete. The coefficient for the integrity wish is −0.96, which is 0.30 more negative than the coefficient for the unrelated wish ($p < .001$; 55,284 interviews in 81 countries). Competition between tags may thus account for a large part of the gap, and not for all of it. A friction wish goes with fewer integrity wishes even when it is compared with an unrelated wish. This is consistent with the result for H2’b: the two kinds of wish do not come together, and the tagging does not fully explain why.

### Shares of integrity wishes by country and region (descriptive)

The model gives one average estimate for 81 countries. The country shares behind Figure 2 show how large the differences between countries are. Among countries with at least 200 such interviews, the integrity share ranges from 17.8% in interviews from Italy and 19.3% from Germany to 60.1% from Ukraine and 63.5% from Nigeria. By World Bank region, counting all countries in the region, it is 50.2% in Latin America and the Caribbean, 48.6% in Sub-Saharan Africa, 43.8% in North America, 37.5% in South Asia, 31.0% in East Asia and Pacific, 29.8% in the Middle East, North Africa, Afghanistan and Pakistan, and 29.7% in Europe and Central Asia. North America is high for its level of control of corruption: Canada (40.9%) and Germany (19.3%) have similar values of the indicator (1.59 and 1.68). These shares are raw, with no controls. They show the size of the differences behind the result for H2’a and are not a further test of it. The exploratory part of this section returns to North America by splitting the integrity wish into its two tags.

### Shares of the keep tag by region and income group (descriptive)

The model of H3 gives one average estimate for 81 countries. The shares behind Figure 4 show how large the differences are. By region, the law-and-government keep tag appears in 9.3% of keep answers in North America and 8.2% in Europe and Central Asia, against 4.9% in Latin America and the Caribbean and 4.6% in Sub-Saharan Africa. By income group, the tag appears in 8.2% of keep answers in high-income countries, against 5.1% in upper-middle-income countries, 4.9% in lower-middle-income countries and 5.1% in low-income countries. Across the 81 countries the share ranges from 2.2% to 12.3%. These shares show the size of the differences behind the result for H3 and are not a further test of it.

### Reasons for keeping law and government

People who want law and government kept as they are give different reasons, and the release tags these reasons. This analysis asks whether the reasons differ with control of corruption, among interviews with the law-and-government keep tag. The share that give “Human control” as the reason increases by 6.3 pp when control of corruption increases by one standard deviation [+2.9, +9.7] ($p < .001$; $n = 9{,}877$). E3 agrees, and E2 has the same sign with an interval that includes zero. Fairness and dignity show no gradient. Where corruption is better controlled, these people more often say that humans should stay in control. They do not more often cite fairness or dignity. This is consistent with the result for H3: where corruption is better controlled, the law-and-government keep tag is more common, and interviews with the tag more often give human control as the reason.

## Exploratory analyses

The analyses in this part were specified on December 21 and 22, 2026, after the results above were seen. They are exploratory. They are not among the six hypothesis tests, and they change no verdict in Table 5.

### Corruption and concentrated power

The integrity wish combines two tags, less corruption and less concentrated power. This section conducts an exploratory analysis that treats the two tags separately, to see which of them carries the result for H2’a. Among interviews with a government friction or integrity wish ($n = 32{,}081$), the share with the corruption tag decreases by 6.7 pp when control of corruption increases by one standard deviation [−9.9, −3.4]. E2 and E3 agree. The share with the concentrated-power tag shows no clear association with control of corruption. When control of corruption increases by one standard deviation, the share with the concentrated-power tag changes by +1.0 pp [−0.1, +2.2], and the E2 and E3 intervals also include zero. The association between integrity wishes and control of corruption therefore lies in the corruption wishes. This is consistent with the result for H2’a and narrows it to wishes about corruption.

The split also accounts for part of the North American exception noted in the descriptive part above. North America has the highest share of concentrated-power wishes of the seven regions, 17.5% [16.5, 18.5], against 10.2% [9.7, 10.8] in Europe and Central Asia. Its corruption share, 30.1% [29.0, 31.3], ranks fourth. The region is mostly the United States (5,411 of 6,116 interviews), where the corruption share is 30.4% [29.2, 31.6] and the power share 17.7% [16.7, 18.7]. One limit applies. The two tags sit in one list and may compete.

### Friction wishes and integrity wishes taken separately

The test of H2’a compares the two kinds of wish with each other, so it cannot show which kind differs with control of corruption (Section 5.3). We therefore model each kind of wish on its own, in wider groups of interviews. In these groups many interviews have neither kind of wish, so a lower share of one kind is not automatically a higher share of the other. In the full data, 57,044 interviews have a government wish, and 33,091 of them have a friction or an integrity wish. The models have two uses. The rows for integrity wishes are a robustness check on the denominator of H2’a: they show whether the result depends on the group of interviews in which the share is taken. The rows for friction wishes answer a new question, which kind of wish differs with control of corruption. Like everything in this part, both were specified after the results were seen.

Table 6 gives the results for two samples: all interviews that answered the change question, and the interviews with a government wish. We call an association clear when the 95% intervals of all three estimators exclude zero and have the same sign. When none of them excludes zero, we say that there is no clear association. These rules were fixed before the models were run.

**Table 6. Exploratory: friction wishes and integrity wishes as separate outcomes. The column E1 gives the change in the share with the outcome, in pp, when control of corruption increases by one standard deviation [95% CI], from the main model. Table A3 gives E2 and E3. The column Share gives the share with the outcome in the sample. Samples: all answers (n = 166,812) and interviews with a government wish (n = 55,284). Each covers 81 countries.**

| Sample | Outcome | Share | E1 |
| --- | --- | --- | --- |
| All answers | Any government wish | 33.1% | −2.4 [−4.2, −0.7] |
| All answers | Friction wish | 13.7% | −1.0 [−2.3, +0.3] |
| All answers | Integrity wish | 7.3% | −2.0 [−2.9, −1.1] |
| All answers | Corruption wish | 5.8% | −2.1 [−2.9, −1.2] |
| All answers | Concentrated-power wish | 1.9% | +0.1 [−0.2, +0.3] |
| Government wish | Friction wish | 41.5% | −0.1 [−2.6, +2.4] |
| Government wish | Integrity wish | 22.0% | −4.2 [−6.2, −2.3] |
| Government wish | Corruption wish | 17.4% | −4.7 [−6.8, −2.7] |
| Government wish | Concentrated-power wish | 5.9% | +0.4 [−0.3, +1.1] |

Among tagged interviews with a government wish, 41.5% have a friction wish and 22.0% have an integrity wish. The share with a friction wish shows no clear association with control of corruption: it changes by −0.1 pp when control of corruption increases by one standard deviation [−2.6, +2.4]. The share with an integrity wish decreases by 4.2 pp when control of corruption increases by one standard deviation [−6.2, −2.3]. In E2 the interval just includes zero, so this association is not clear by our rule. For corruption wishes alone the association is clear: the share with a corruption wish decreases by 4.7 pp when control of corruption increases by one standard deviation [−6.8, −2.7]. The share with a wish about concentrated power shows no clear association with control of corruption.

Among all interviews that answered the change question, 13.7% have a friction wish and 7.3% have an integrity wish. The share with a friction wish again shows no clear association with control of corruption (−1.0 pp [−2.3, +0.3]). The share with an integrity wish decreases by 2.0 pp when control of corruption increases by one standard deviation [−2.9, −1.1]. In E2 the interval includes zero, so this association is not clear by our rule either. These estimates need more care than the others. The interview question about change names government as an example, so the share of interviews that mention government at all may differ across countries and languages for reasons unrelated to public administration. The estimators do not agree on the sign of the association between that share and control of corruption (Table A3, row “Any government wish”).

In both samples the estimates for integrity wishes are negative, and the share with a friction wish shows no clear association with control of corruption. Put simply, where corruption is better controlled, people less often have integrity wishes, but they do not clearly more often wish for less red tape. By our rule the association is clear for corruption wishes among interviews with a government wish, where all three estimators agree. This is consistent with the result for H2’a in the main model. It is less certain for integrity wishes as a whole, because in E2 the interval includes zero in both samples. Note that “no clear association” is not evidence that there is none.

### Harm share by income group

This analysis asks whether AI help with paperwork goes wrong equally often in richer and poorer countries. Among tagged paperwork answers given under the “better” or the “worse” question, the harm share differs across World Bank income groups. It is 28.9% [28.0, 29.7] in high-income countries, 34.9% [33.5, 36.3] in upper-middle-income countries, 34.3% [31.8, 36.6] in lower-middle-income countries and 39.0% [24.2, 54.3] in low-income countries. That is about 29 in 100 paperwork stories in high-income countries, against 34 to 35 in 100 in the two middle-income groups. These shares are unweighted and have no controls. The low-income group rests on 25 interviews with a “better” answer and 16 with a “worse” answer.

## 5.6 Where the associations come from: re-estimations on part of the data

Re-estimating a model without one country, one region or one group of interviews shows whether that country, region or group carries the result (Section 4.4). If the estimate changes little, the result does not depend on it. This section reports the re-estimations for the three supported hypotheses.

### Compliance burden and online services (H1’b)

In the main model, the coefficient of the interaction between compliance burden and online services is 0.095 [0.028, 0.162]. The interaction does not come from one region: leaving out one region at a time gives coefficients between 0.077 (without Europe and Central Asia) and 0.165 (without Latin America and the Caribbean). The coefficient also changes little with English interviews only (0.091), without the United States (0.091), without software last-use interviews (0.080), without possible VPN users (0.089), and without the United Arab Emirates, Saudi Arabia and Azerbaijan (0.089). It is much larger among the 50 countries with at least 500 interviews (0.329 [0.183, 0.474]), so the countries with fewer interviews lower the main estimate. In two of these re-estimations the interval includes zero: English interviews only ($p = .11$) and without Europe and Central Asia ($p = .064$). Without region dummies the coefficient is 0.106 [0.035, 0.177], so the interaction appears across regions as well as within them.

### Integrity wishes and control of corruption (H2’a)

In the main model, the share with an integrity wish decreases by 5.8 pp when control of corruption increases by one standard deviation [−9.2, −2.5]. This association does not come from one region or from the United States. Leaving out one region at a time gives decreases between 4.4 pp (without Sub-Saharan Africa) and 7.1 pp (without Latin America and the Caribbean), and without the United States the decrease is 5.7 pp. The decrease is similar with English interviews only (6.1 pp), without software last-use interviews (6.5 pp) and without possible VPN users (6.1 pp). It is smallest among the 50 countries with at least 500 interviews (4.0 pp [−7.8, −0.1]). No interval in these re-estimations includes zero, and the one that comes closest is without Europe and Central Asia (4.8 pp, $p = .049$). Without region dummies the decrease is 4.9 pp [−8.7, −1.2], so the association appears across regions as well as within them.

### The law-and-government keep tag (H3)

In the main model, the share with the law-and-government keep tag increases by 0.79 pp when control of corruption increases by one standard deviation [+0.09, +1.48]. This association does not come from one region or from the United States. Leaving out one region at a time gives estimates between +0.69 pp (without the Middle East, North Africa, Afghanistan and Pakistan) and +0.91 pp (without East Asia and Pacific), and without the United States the estimate is +0.74 pp. The estimate is similar with English interviews only (+0.89 pp), among the 50 countries with at least 500 interviews (+0.82 pp), without software last-use interviews (+0.98 pp) and without possible VPN users (+0.78 pp). These re-estimations use fewer interviews or countries than the main model, and the lower bound of the main interval is already close to zero (+0.09). In five of them the interval includes zero: English interviews only ($p = .074$), countries with at least 500 interviews ($p = .052$), and leaving out Europe and Central Asia (+0.73 pp, $p = .15$), Latin America and the Caribbean (+0.84 pp, $p = .054$) or the Middle East, North Africa, Afghanistan and Pakistan ($p = .051$). Without region dummies the estimate is +0.46 pp [−0.19, +1.10]. This suggests that the association is stronger among countries in the same region than across regions. The result is small and imprecise, and it does not change sign in any re-estimation.

### Europe and Central Asia

Europe and Central Asia supplies 32 of the 81 countries, so the re-estimations without it matter most. The weak burden association for H1’a depends most on this region: without it, tagged paperwork use increases by 0.20 pp when compliance burden increases by one standard deviation, against 0.50 pp in the main model. The estimates for H1’b, H2’a and H3 change less without this region.

## 5.7 Other estimators and robustness checks

### The other two estimators

The six tests and the analyses in Section 5.5 were also estimated with E2 and E3 (Table 4), and Appendix A gives these estimates (Tables A2 and A3). For H2’a, H3 and H4, the three estimators lead to the same reading. For H1’a, the interval of the main model includes zero ($p = .052$), while the intervals of E2 and E3 exclude zero. For H1’b, the interval of E2 includes zero ($p = .063$). For H2’b, the interaction is negative on the logit scale in the main model ($p = .019$) and not significant on the probability scale in E3 ($p = .71$). No verdict changes, because the plan takes each test from the main model. Where only the E2 interval includes zero, the lower precision of E2 is a likely reason, because E2 has only 81 observations (Appendix A).

### Robustness checks with a different measure

The robustness checks change only how something is measured (Section 4.4). We report them for the three supported hypotheses.

For H1’b, the interaction coefficient is 0.093 [0.019, 0.168] with main tags only and 0.070 [−0.004, 0.144] with the 2015 to 2019 Doing Business mean, against 0.095 [0.028, 0.162] in the main model.

For H2’a, the two robustness checks agree with the main model. With main tags only, the share with an integrity wish decreases by 5.5 pp when control of corruption increases by one standard deviation [−9.8,

−1.1]. With V-Dem’s corruption index, the share decreases by 8.6 pp [−11.5, −5.7]. In the main model it decreases by 5.8 pp [−9.2, −2.5].

For H3, the two robustness checks also agree with the main model. With main tags only, the share with the law-and-government keep tag increases by 0.54 pp when control of corruption increases by one standard deviation [+0.10, +0.99]. With V-Dem’s corruption index, the share increases by 0.98 pp [+0.25, +1.70]. In the main model it increases by 0.79 pp [+0.09, +1.48].

# 6 Discussion

Two expectations from earlier research framed this paper (Section 2). The first was that people who want less red tape also want less corruption. The second was that people use AI most where official procedures are heaviest. The interviews do not support the first, and they bear out the second only where online public services are strong. Sections 6.1 and 6.2 discuss what each result means for the research it comes from.

## 6.1 Red tape and corruption are two requests

The tollbooth view holds that red tape and corruption are parts of one problem, because complex procedures create openings for bribery (Djankov et al. 2002; Guriev 2004). If people saw the two in this way, those who ask AI for less red tape would also ask for less corruption. In the tagged interviews they do not. A friction wish goes with a lower probability of an integrity wish, and this gap is larger than the gap for an unrelated wish (Sections 5.3 and 5.5).

The two asks also differ across countries in different ways. Among these users, what people want AI to change in government differs with the measured control of corruption in their country. Where control of corruption is higher, wishes lean toward friction: less paperwork and faster service. Where it is lower, a larger share of wishes concerns corruption. This result is also supported by exploratory models in which each kind of wish is calculated on its own (Figure 3; Section 5.5). Among interviews with a government wish, the share with an integrity wish decreases when control of corruption increases. The share with a friction wish shows no clear association with control of corruption in either of the two samples we examined. On this reading, the lean toward friction where control of corruption is higher mostly reflects fewer wishes about corruption. The gap between countries is wide. The integrity share is below 20% in interviews from Italy and Germany and above 60% in interviews from Ukraine and Nigeria.

A further exploratory result sharpens this picture (Section 5.5): the association with control of corruption is found for wishes about corruption and not clearly for wishes about concentrated power, which are most frequent in interviews from North America.

These results bear on theory in three ways. First, the tollbooth view is a theory of how rules and corruption arise inside the state (Section 2.3). Our results are about what people ask for. Red tape and corruption may share causes and still be different problems for the people who meet them. Second, the two asks follow a contrast that research on the quality of government already draws. Rothstein and Teorell (2008) set impartiality apart from efficiency. A wish for less corruption is about how fairly public power is used, and a wish for less red tape is about how efficiently public services work. In these interviews the first differs with control of corruption, and the second does not clearly differ. Third, research on public attitudes to AI in government studies whether people accept specific systems (Section 2.4). It does not ask what people want AI to do. Our results suggest that people want different things from AI in government, and that what they want differs with control of corruption.

One reading of the two asks is priority. People may not name every wish they have, and they may name the problem that presses most. If this were the whole story, wishes for less red tape should be more frequent where wishes for less corruption are rarer. We do not see this clearly: the share with a friction wish shows no clear association with control of corruption (Section 5.3). This reading therefore remains open.

Some corruption answers carry a second theme, which is doubt about who would control the AI:

> “I live in a country that have a lot of corruption maybe make Ai run the country should be Great but how Can I know who is control an ai”

For work on AI in public administration, this suggests that “AI for government” is not a single demand. Tools that fill in forms or shorten queues answer the friction ask. The corruption ask is about oversight, transparency and impartiality, and the same participants worry about who holds the system to account.

## 6.2 AI assistance and online public services

Research on administrative burden and on intermediaries suggests that people seek help where the state asks more of them (Section 2.2). For AI assistants, the interviews show this pattern only where online services are strong. Across all countries, tagged paperwork use is not clearly higher where compliance burden is higher. Where online services are strong, tagged paperwork use is higher where compliance burden is higher. Where online services are weak, this relationship seems absent (Section 5.2).

This pattern says something about what kind of intermediary an AI assistant is. A human intermediary can act for a person in dealings with an office. An AI assistant explains a rule, drafts a letter or checks a form. This is the administrative work that digital self-service has moved to citizens (Madsen et al. 2022), and it is the work that requires administrative literacy (Döring 2021). An assistant can therefore help most when the procedure itself can be completed online. The pattern fits an assistant that adds to online public services, and it does not fit one that stands in for them.

The exploratory comparison by income group adds a point about who is exposed when AI help fails (Section 5.5). Among tagged paperwork answers, the share of “worse” answers is 28.9% in high-income countries, against 34.9% in upper-middle-income countries and 34.3% in lower-middle-income countries. These shares have no controls, and the comparison needs a dedicated test.

## 6.3 Keeping law and government in human hands

Wanting law and government kept as they are is more common where control of corruption is higher, although the estimate is small and imprecise. It does not come from one world region, and it appears to be stronger among countries in the same region than across regions (Section 5.6). Among tagged interviews, human control is more often the stated reason where control of corruption is higher. We find no support for the idea that people with a government wish more often want AI kept in a supporting role.

Read together with Section 6.1, the pattern among these users has two sides. Where control of corruption is higher, wishes lean toward less red tape and away from curbing corruption, and law and government are more often named as something AI should not change.

## 6.4 Implications for design

Two implications follow for assistants that people bring to citizen-state encounters. They are suggestions grounded in descriptive results.

- **Show the source and the jurisdiction.** In tagged paperwork stories that went wrong, wrong information is the dominant tag. One participant described the assistant they want.

> “What I would really want is an AI that understands the local regulatory environment, knows which authority is responsible, uses the latest official rules, and can clearly show me where its answer came from.”

- **Slow down at the point of submission.** The harm story quoted in Section 5.5 involves wrong information about a visa. A prompt to check the official source before submitting addresses that point.

# 7 Limitations

The results describe a self-selected group and rest on measures with known gaps.

- **Who was interviewed.** Participants are Claude users who chose to be interviewed and to publish. Nothing here describes national populations. Claude is unavailable in the most closed countries, so differences across governance levels are probably understated.
- **Associations only.** The country measures vary across 81 countries, and Europe and Central Asia supply 32 of them and much of the variation. No estimate is causal. Control of corruption is one of several related ratings of how a state is run, so the associations may not be specific to corruption.
- **Self-reports.** The interviews record what people say they did and wanted. They do not record behavior, and the interviewer was an AI system made by the company whose product the participants use.
- **Released tags.** Tags were assigned after reading the whole interview, and follow-up questions adapt to earlier answers. Tagging may differ by language: tagged paperwork shares are high in French, Spanish, Italian and German interviews, which may partly reflect language. The paperwork tag marks official and legal paperwork of any kind, so it also covers matters with private parties and work done for clients.
- **Question wording.** The change question names government as an example, so levels of government wishes cannot be interpreted.
- **Country measures.** Doing Business data are from 2019, and the series was discontinued after data irregularities. The usage index covers April and May 2026 and predates the interviews. Taiwan is excluded for lack of covariates. The share of software users differs by country, which the models control for but do not remove.

- **Exploratory analyses.** The exploratory analyses in Section 5.5 were specified after the other results were seen, and the p-values of their many estimates are not adjusted. In the models of friction and integrity wishes taken separately, the three estimators do not always agree (Appendix A, Table A3).

# 8 Data and AI use

**Data and license.** The interviews are public under CC BY 4.0, and participants agreed to their publication. The release asks users not to try to identify or contact anyone in it. We made no attempt to identify participants and did not link interviews to any outside source. Derived variables in this project are modifications of the licensed material.

**Quotations.** Every quotation is a verbatim excerpt, re-extracted from the transcript by position, with spelling unchanged. We give the quotations without adding anything about the person. Earlier work re-identified some participants in a previous public release of AI-led interviews (Lermen et al. 2026; Li 2026), which is why the quotations here are short.

**Use of AI in the research.** The analysis code was the result of a collaboration between an AI coding assistant and the author. AI helped polish and revise the manuscript.

**Dependence on one company.** The publisher of the interviews also built the interviewer and the product the participants use, and it assigned the tags that our measures are built from.

**Data citation.** Handa, K., et al. (2026). What Half a Million People Want from AI. Anthropic. https://www.anthropic.com/institute/your-thoughts-on-ai/

# Appendix A: supplementary material

Four analyses named in the plan are not reported in the text: the two components of compliance burden taken separately, the comparison of tagged paperwork use with request topics in the Anthropic Economic Index, the split of countries by V-Dem’s electoral democracy and impartial administration measures, and the model of H3 with the impartial administration measure in place of control of corruption.

Addendum F, exploratory analyses, was committed on December 21, 2026, before its models were run. One analysis of addendum F is not reported in the text: the models that include impartial administration and electoral democracy, with and without control of corruption.

Addendum G, exploratory analyses of friction wishes and integrity wishes as separate outcomes, was committed on December 22, 2026, before its models were run.

The results of the analyses that are not reported in the text are available from the author on request.

## Adjustment for multiple testing

The plan gives one test for each hypothesis, so there are six tests in all. With six tests, the chance that at least one p-value falls below 0.05 by chance alone is larger than with one test. The plan therefore adjusts the six p-values with the Benjamini-Hochberg procedure. It ranks the p-values from smallest to largest and multiplies each by six divided by its rank, so the smallest is multiplied by six and the largest stays as it is. If an adjusted value would be larger than the one ranked after it, it is set equal to that one; this does not occur here. We call the adjusted value q.

In the plan, a hypothesis is supported only if the test coefficient has the predicted sign and $q < 0.05$. Table A1 gives p and q for the six tests. No verdict differs between p and q.

**Table A1. The six tests with p-values and adjusted p-values (q).**

| Hypothesis | p | q | Plan verdict |
| --- | --- | --- | --- |
| H1’a Burden | .052 | .063 | Not supported |
| H1’b E-government | .006 | .017 | Supported |
| H2’a Mix | <.001 | .004 | Supported |
| H2’b Tollbooth | .019 | .038 | Not supported (premise reversed) |
| H3 Bounded delegation | .027 | .040 | Supported |
| H4 Supporting role | .62 | .62 | Not supported |

## The other two estimators for the six tests

Sections 5.1 to 5.4 report the main model for each of the six tests. Table A2 sets the other two estimators, E2 and E3, next to it. For H2’b and H4 the main model is the logit with country fixed effects. For these two tests, E2 is a country-level regression of each country’s log odds ratio on control of corruption, and E3 is a linear probability model with country fixed effects.

**Table A2. The six tests with the three estimators. Values in pp are on the probability scale, and values without a unit are on the logit scale. Brackets are 95% intervals.**

| Hypothesis | Main model | E2 | E3 |
| --- | --- | --- | --- |
| H1’a Burden | +0.50 pp [−0.02, +1.01], $p = .052$ | +0.88 pp [+0.31, +1.46], $p = .003$ | +0.49 pp [+0.03, +0.95], $p = .036$ |
| H1’b E-government | 0.095 [0.028, 0.162], $p = .006$ | 0.110 [−0.006, 0.226], $p = .063$ | +0.65 pp [+0.27, +1.02], $p < .001$ |
| H2’a Mix | −5.8 pp [−9.2, −2.5], $p < .001$ | −8.9 pp [−17.4, −0.3], $p = .044$ | −5.4 pp [−7.9, −2.9], $p < .001$ |
| H2’b Tollbooth | −0.155 [−0.284, −0.025], $p = .019$ | −0.202 [−0.453, 0.050], $p = .12$ | +0.4 pp [−1.5, +2.2], $p = .71$ |
| H3 Bounded delegation | +0.79 pp [+0.09, +1.48], $p = .027$ | +1.80 pp [+0.30, +3.30], $p = .020$ | +0.95 pp [+0.32, +1.57], $p = .003$ |
| H4 Supporting role | 0.012 [−0.036, 0.061], $p = .62$ | 0.027 [−0.118, 0.171], $p = .72$ | −0.1 pp [−0.8, +0.7], $p = .89$ |

The three estimators lead to the same reading for H2’a, H3 and H4. For H2’a and H3, all three intervals exclude zero and have the same sign. For H4, no estimator shows an association.

For H1’a and H1’b, the three estimates have the same sign, and one of the three intervals includes zero. For H1’a it is the interval of the main model ($p = .052$), while the intervals of E2 and E3 exclude zero.

H1’a stays “not supported”, because the plan takes the test from E1. For H1’b it is the interval of E2 ($p = .063$).

H2’b is the exception. In the main model its interaction is negative on the logit scale (−0.155, $p = .019$). On the probability scale, in E3, the interaction is +0.4 pp and not significant ($p = .71$). H2’b is not supported in either case, because its premise is reversed (Section 5.3).

## The other two estimators for the additional planned and exploratory analyses

Section 5.5 reports the main model, E1, for the additional planned and exploratory analyses. Table A3 sets E2 and E3 next to it.

**Table A3. Additional planned and exploratory analyses with the three estimators. Each cell gives the change in the outcome, in pp, when control of corruption increases by one standard deviation [95% CI].**

| Analysis | Outcome | E1 | E2 | E3 |
| --- | --- | --- | --- | --- |
| Three-way split of government wishes | Only friction wishes | +5.8 [+2.5, +9.2] | +8.9 [+0.3, +17.4] | +5.4 [+2.9, +7.9] |
| Three-way split of government wishes | Only integrity wishes | −3.8 [−6.8, −0.9] | −6.7 [−13.6, +0.3] | −3.5 [−5.8, −1.2] |
| Three-way split of government wishes | Both kinds of wish | −1.9 [−3.0, −0.7] | −2.6 [−4.9, −0.3] | −1.9 [−3.1, −0.8] |
| Reasons for keeping law and government | “Human control” as the reason | +6.3 [+2.9, +9.7] | +5.4 [−1.0, +11.9] | +6.3 [+3.6, +8.9] |
| Corruption and concentrated power | Corruption tag | −6.7 [−9.9, −3.4] | −8.9 [−16.0, −1.7] | −6.3 [−9.0, −3.6] |
| Corruption and concentrated power | Concentrated-power tag | +1.0 [−0.1, +2.2] | −0.1 [−3.6, +3.3] | +1.4 [−0.2, +2.9] |
| Wishes taken separately, all answers | Any government wish | −2.4 [−4.2, −0.7] | +1.9 [−3.4, +7.2] | −1.7 [−3.1, −0.2] |
| Wishes taken separately, all answers | Friction wish | −1.0 [−2.3, +0.3] | +2.3 [−1.5, +6.1] | −0.4 [−1.5, +0.8] |
| Wishes taken separately, all answers | Integrity wish | −2.0 [−2.9, −1.1] | −1.3 [−3.4, +0.8] | −1.6 [−2.4, −0.9] |
| Wishes taken separately, all answers | Corruption wish | −2.1 [−2.9, −1.2] | −1.4 [−3.2, +0.5] | −1.7 [−2.4, −1.0] |

| Analysis | Outcome | E1 | E2 | E3 |
| --- | --- | --- | --- | --- |
| Wishes taken separately, all answers | Concentrated-power wish | +0.1 [−0.2, +0.3] | +0.1 [−0.6, +0.8] | +0.1 [−0.2, +0.4] |
| Wishes taken separately, government wish | Friction wish | −0.1 [−2.6, +2.4] | +4.5 [−1.9, +10.8] | +0.7 [−1.5, +2.8] |
| Wishes taken separately, government wish | Integrity wish | −4.2 [−6.2, −2.3] | −4.9 [−9.9, +0.2] | −3.8 [−5.4, −2.2] |
| Wishes taken separately, government wish | Corruption wish | −4.7 [−6.8, −2.7] | −4.9 [−9.3, −0.5] | −4.1 [−5.9, −2.3] |
| Wishes taken separately, government wish | Concentrated-power wish | +0.4 [−0.3, +1.1] | 0.0 [−1.8, +1.9] | +0.5 [−0.3, +1.4] |

Where only the E2 interval includes zero (H1’b in Table A2 and six rows in Table A3), the lower precision of E2 is a likely reason. E2 has one observation per country, its intervals are wider than those of E1 in every row of both tables, and in all of these cases except one its estimate has the same sign as the E1 estimate. The exception is the share with any government wish, where the E2 estimate has the opposite sign.